\documentclass[sigconf,natbib=false]{acmart}

\usepackage{multirow}
\usepackage{booktabs}
\usepackage{makecell}

\AtBeginDocument{%
  }

\setcopyright{acmlicensed}
\copyrightyear{2027}
\acmYear{2027}
\acmDOI{XXXXXXX.XXXXXXX}
\acmConference[SAC'27]{The 42nd ACM/SIGAPP Symposium on Applied Computing}{April 5--9, 2027}{Gwangju, South Korea}
\acmISBN{979-X-XXXX-XXXX-X/27/04}

\RequirePackage[
  datamodel=acmdatamodel,
  style=acmnumeric,
  ]{biblatex}

\begin{document}

\title{Retrieval Fairness vs. Generation Fairness:\\An Analysis with Fair Ranking Data from NTCIR and TREC}
% Please make sure that the short title does not exceed the width of one column
% \renewcommand{\shorttitle}{Shorttitle is: Hope}

\author{Hanpei Fang}
\authornote{Equal contribution.}
\email{hanpeifang@ruri.waseda.jp}
\affiliation{%
  \institution{Waseda University}
  \city{Shinjuku City}
  \state{Tokyo}
  \country{Japan}
}

\author{Sijie Tao}
\authornotemark[1]
\authornote{This work was conducted while
he was a student at Waseda University.}
\email{tsjmailbox@ruri.waseda.jp}
\affiliation{%
  \institution{Waseda University}
  \city{Shinjuku City}
  \state{Tokyo}
  \country{Japan}
}

\author{Tetsuya Sakai}
\email{tetsuyasakai@acm.org}
\affiliation{%
  \institution{Waseda University}
  \city{Shinjuku City}
  \state{Tokyo}
  \country{Japan}
}

%This command displays author info in page headers
% Please use the following convention:
% One author: J. Smith
% Two authors: J. Smith and I. Jones
% Three and more authors: J. Smith et al.
\renewcommand{\shortauthors}{Fang et al.}

\begin{abstract}
Fairness in Information Retrieval (IR) is typically evaluated over retrieved rankings, but Retrieval-Augmented Generation (RAG) changes how retrieved information is ultimately presented to users.
Recent work has shown that generation-stage fairness can differ from retrieval-stage fairness, yet it remains unclear whether fairness relationships among retrieval runs are preserved after generation.
We study this question using participant runs from the NTCIR FairWeb-1/2 tasks and the TREC 2021/2022 Fair Ranking tracks.
Using the Group Fairness and Relevance (GFR) framework, we measure group fairness (GF) at both the retrieval and generation stages across 14 open-source generators from five model families.
Topics with higher retrieval-stage GF generally have higher generation-stage GF, but generation-stage GF is lower on average across all datasets.
Moreover, generation can change the fairness-based ordering of retrieval runs, such that a run that is fairer at retrieval is not always fairer after generation.
The retrieval--generation GF gap also varies with model size, but larger models do not consistently yield smaller gaps.
These findings show that retrieval-stage fairness alone is insufficient to characterize the fairness of RAG outputs.
\end{abstract}




\maketitle

\section{Introduction}

Consider a student searching for ``information retrieval researchers'' to learn who works in the field.
If the top-ranked results overwhelmingly represent only one demographic group, the ranking may give the impression that the field itself is similarly homogeneous, even when researchers from other groups are also relevant.
Group fairness in ranking concerns such disparities in exposure: not only which items are retrieved, but also how prominently different groups are represented to users.

Fairness has therefore become an established concern in Information Retrieval (IR), where ranked results determine which items receive attention and which groups are represented to users~\cite{kdd18singh,cikm20diaz,sigir22raj}.
This growing concern has motivated both fairness-aware ranking methods~\cite{10.1145/3132847.3132938, kdd18singh, 10.1145/3397271.3401100, 10.1145/3543507.3583296, 10.1145/3626772.3657766, 10.1145/3805712.3809614} and shared tasks such as the NTCIR FairWeb tasks~\cite{fw1ov,fw2ov} and the TREC Fair Ranking tracks~\cite{ekstrand2022overview,ekstrand2023overview}.
In these tasks, group fairness is evaluated over ranked results shown on a search engine results page (SERP) by comparing the group distribution achieved across ranks with a target distribution.

Retrieval-Augmented Generation (RAG), however, changes how retrieved information is presented to users.
Retrieved items determine which evidence is available to the LLM, but users ultimately consume a generated answer rather than a SERP.
The generator may omit retrieved entities, repeat them, or present them in an order different from the retrieved ranking.
Consequently, a group distribution that is balanced at retrieval is not necessarily preserved in the final output.
% Retrieved items determine which evidence is available to the LLM, but users ultimately consume a generated answer rather than a SERP.
% The LLM therefore decides which evidence to use and how to present it.
% When a RAG answer presents multiple entities, those entities can appear in an order that differs from the retrieved ranking.
% The generator may omit some retrieved entities, repeat others, or place them in different positions.
% Consequently, a group distribution that is balanced at retrieval is not necessarily the distribution exposed in the final output.

This mismatch raises two related questions: whether retrieval-stage group fairness (GF) is associated with generation-stage GF at the topic level, and whether generation preserves the fairness-based ordering of retrieval systems.
The latter is particularly relevant to system selection, since a retrieval system that appears fairer before generation may not remain so in the final output.
% This potential mismatch in group exposure between retrieval and generation raises two central questions.
% First, do topics with higher retrieval-stage group fairness (GF) also tend to yield outputs with higher generation-stage GF?
% This asks whether retrieval-stage GF and generation-stage GF are positively correlated.
% Even if group fairness at the retrieval and generation stages is correlated, generation may alter the relative fairness of retrieval systems. 
% A system that is fairer before generation may not remain so in the final output. This leads to our second question: does generation change the fairness-based ordering of retrieval systems?
% This distinction has practical implications for RAG system development because the choice of retrieval systems is a crucial design decision: fairness scores are used not only to characterize systems but also to determine which retrieval system should be adopted.

Recent work has studied fairness-aware retrieval, group representation in generated outputs, and the fairness gap between retrieval and generation~\cite{10656524,Kim_towards_fair_rag,wu-etal-2025-rag,amazon_gf_gap}.
These studies suggest that retrieval choices affect downstream fairness and that generation may not preserve retrieval-stage fairness.
However, it remains unclear whether a retrieval system that is fairer than another before generation also remains fairer in the generated output.
% Recent work has studied fairness-aware retrieval, group representation in
% generated outputs, and the fairness gap between the retrieval and generation
% stages~\cite{10656524,Kim_towards_fair_rag,wu-etal-2025-rag,amazon_gf_gap}.
% Collectively, these studies suggest that retrieval choices can affect downstream fairness and that generation may not preserve the fairness of retrieval.
% However, it remains unclear whether a retrieval system that is fairer than another before generation also remains fairer in the generated output.
% Participant runs submitted to shared tasks provide a diverse set of systems that enables us to compare their relative fairness before and after generation.

To examine these questions, we analyze participant runs from the NTCIR-17 FairWeb-1 task~\cite{fw1ov}\footnote{\url{https://sakailab.com/fairweb1/}}, the NTCIR-18 FairWeb-2 Web Search subtask~\cite{fw2ov}\footnote{\url{https://sakailab.com/fairweb2/}}, and the TREC 2021\footnote{\url{https://fair-trec.github.io/2021/}} and 2022\footnote{\url{https://fair-trec.github.io/}} Fair Ranking tracks~\cite{ekstrand2022overview,ekstrand2023overview}, together with controlled runs constructed for this study.
We measure GF at both retrieval and generation using the Group Fairness and Relevance (GFR) framework~\cite{sakai_gfr}, and evaluate 14 open-source generators from five model families.
% To examine changes in group fairness between the retrieval and generation stages, we analyze participant runs submitted to the NTCIR-17 FairWeb-1 task, the NTCIR-18 FairWeb-2 Web Search subtask, and the TREC 2021 and 2022 Fair Ranking tracks, together with controlled runs constructed for this study.
% At both the retrieval and generation stages of a RAG system, we compute GF using the measures defined in the Group Fairness and Relevance (GFR) framework~\cite{sakai_gfr}.
% We evaluate 14 open-source language models used as generators, spanning five model families and developed by four organizations.
% Since these model families include models of multiple sizes, we also examine how the retrieval--generation GF gap varies with model size.

We investigate the following research questions:
\begin{itemize}
    \item \textbf{RQ1:} To what extent is retrieval-stage GF preserved in
    generated outputs across datasets and attribute sets?
    \item \textbf{RQ2:} To what extent does generation preserve the fairness-based ordering of retrieval systems?
    \item \textbf{RQ3:} How does the retrieval--generation GF gap vary with model size?
    % How does the retrieval--generation GF gap vary across generator families and model sizes?
    % How about:
    % How does the retrieval--generation GF gap vary across generator model sizes?
\end{itemize}

% Across the four datasets, retrieval-stage and generation-stage GF are positively associated at the topic level, but generation generally reduces GF and can change the relative ordering of retrieval systems. 
% Controlled comparisons further show that generation tends to narrow fairness differences between retrieval rankings and can occasionally make a less fair retrieval ranking appear fairer after generation.
% The retrieval--generation GF gap also varies with model size, but larger models do not consistently yield smaller gaps.

This study makes three contributions:
\begin{itemize}
    \item We conduct a cross-dataset study of participant runs from four fair-ranking datasets, covering movies, researchers, and Wikipedia articles, with 14 open-source generators from five model families.
    \item We analyze retrieval-to-generation fairness transfer at both the topic and system levels, using GF correlations, system-ordering preservation, and controlled oracle--worst-oracle comparisons.
    \item We analyze whether increasing model size consistently reduces the retrieval--generation GF gap across five generator families.
    % \item We conduct a cross-dataset study using submitted participant runs from four fair-ranking datasets, covering rankings of movies, researchers, and Wikipedia articles, together with 14 open-source generators from five model families.
    % \item We analyze retrieval-to-generation fairness transfer from two complementary perspectives: topic-level rank correlation between retrieval and generation-stage GF, and run-level preservation of fairness-based system orderings. At the run level, we further use matched oracle--worst-oracle pairs to isolate ordering effects while holding the top-10 item set fixed.
    % \item We examine how the retrieval--generation GF gap varies with model size across five model families.
\end{itemize}

% The remainder of the paper is organized as follows.
% Section~2 reviews related work, and Section~3 describes the datasets, RAG pipelines, and evaluation measures.
% Section~4 presents the results and answers the research questions, followed by a discussion in Section~5. 
% Sections~6 and~7 discuss limitations and future work and conclude the paper, respectively.

We provide our code and supplementary materials on GitHub.\footnote{\url{https://github.com/Allen931/retrieval-generation-fairness}}

\section{Related Work}

\subsection{Measuring Fairness in RAG Systems}

Recent studies have examined fairness and bias throughout the RAG pipeline from several perspectives.
Shrestha et al.~\cite{10656524} improve demographic diversity in image-generation RAG through fairness-aware retrieval and reranking, showing that improving retrieval-stage group balance can mitigate bias in generated images.
Other work studies broader fairness vulnerabilities: Bagwe et al.~\cite{bagwe-etal-2025-rag} investigate backdoor attacks that induce biased generation, while Hu et al.~\cite{hu-etal-2025-free} show that fairness can be compromised across multiple RAG tasks even with censored datasets.

Several studies further examine how bias propagates across RAG components.
Zhang et al.~\cite{zhang-etal-2026-evaluating} show across three languages that bias in retrieved documents can be amplified during generation.
Kim et al.~\cite{kim-etal-2025-mitigating} demonstrate interactions among biases introduced by the corpus, embedder, and generator, showing that independently debiasing individual components does not necessarily ensure end-to-end fairness.
Kim and Diaz~\cite{Kim_towards_fair_rag} show that fairness-aware retrieval can improve source attribution without necessarily degrading retrieval effectiveness or generation quality.

Wu et al.~\cite{wu-etal-2025-rag} and Haque et al.~\cite{haque-etal-2026-fair} evaluate fairness at multiple stages of the RAG pipeline and investigate methods for mitigating retrieval and generation bias.
However, they largely treat fairness at the two stages as separate evaluation or intervention targets rather than examining how fairness relationships are preserved from retrieval to generation.

Most directly related to our work, Avula et al.~\cite{amazon_gf_gap} measure the fairness gap between retrieval and generation using AWRF-based exposure measures.
They find a persistent gap in which generation-stage results are less fair than retrieval-stage results, although the gap decreases with larger context windows.
However, their experiments do not use submitted participant runs and therefore do not examine whether the relative fairness ordering of retrieval systems is preserved after generation.
Moreover, their evaluation relies on AWRF-based measures, whose limitations for some group structures motivate our use of the GFR framework, as discussed in the next section.

\subsection{Group Fairness Evaluation in Information Retrieval}

In the IR community, shared tasks have been organized at TREC\footnote{\url{https://trec.nist.gov/}} and NTCIR\footnote{\url{https://research.nii.ac.jp/ntcir/about.html}} to encourage participants to develop fairness-aware systems.
The runs submitted by the participants are evaluated by the task organizers using different fairness evaluation metrics.

In the TREC Fair Ranking Tracks, group fairness is measured using AWRF~\cite{ekstrand2023overview, ekstrand2022overview}.
Other studies, such as those by Jaenich et al.~\cite{jaenich_sigir24} and Yang et al.~\cite{yang_langFair}, also use AWRF for group fairness evaluation.
An extended version of AWRF is used by Abolghasemi et al.~\cite{Abolghasemi_TExFAIR}.
AWRF can be considered a version of Expected Cumulative Exposure (ECE), proposed by Sapiezynski et al.~\cite{awrf}.
It was later named AWRF by Raj et al.~\cite{raj2020comparing}.
AWRF computes the achieved distribution using an nDCG-like decay and quantifies group fairness by comparing it with the target distribution via Jensen-Shannon divergence (JSD)~\cite{MENENDEZ1997307}.
Other classic group fairness evaluation metrics include Skew~\cite{skew_ndkl}, rKL / NDKL~\cite{rKL, skew_ndkl}, ABR~\cite{abr}, and ECE~\cite{awrf}.
Their characteristics, differences and limitations are analyzed in detail by Sakai et al.~\cite{sakai_gfr}.
In particular, AWRF handles intersectional group fairness by taking the Cartesian product of attribute sets, which can behave counter-intuitively when ordinal attribute sets are involved because the resulting joint groups do not preserve their inherent ordering~\cite{sakai_gfr}.

Recent work has further examined how the choice of fairness measure affects evaluation conclusions. 
Schumacher et al.~\cite{schumacher2025properties} conduct an axiomatic analysis of twelve group fairness measures for rankings and show that none satisfies all fourteen desirable properties, with their behavior also depending on whether the ranking covers a full population or a retrieved subset.
From a complementary item-group perspective, Xu et al.~\cite{xu2025elasticity} propose the Elastic Fairness Curve (EF-Curve) to compare accuracy--fairness trade-offs across a continuum of fairness assumptions rather than relying on a single fairness metric, while FairDiverse~\cite{xu2025fairdiverse} provides standardized implementations for evaluating fairness metrics and algorithms.

The Group Fairness and Relevance (GFR) framework~\cite{sakai_gfr} is used to evaluate group fairness (and relevance) at the NTCIR FairWeb tasks.
% GFR was designed to be modular and flexible.
% It was proposed to overcome the limitations of existing group fairness evaluation metrics and is designed to be modular and flexible.
% For every component of the framework, users can select an appropriate metric, allowing the framework to be instantiated for a particular evaluation setting.
For relevance evaluation, GFR supports metrics such as Expected Reciprocal Rank (ERR)~\cite{10.1145/1645953.1646033} and intentwise Rank-Biased Utility~\cite{sakai2021instability}.
Regarding group fairness evaluation, Sakai et al.~\cite{sakai2021evaluating} recommend adopting different functions for nominal and ordinal groups.
JSD~\cite{MENENDEZ1997307} is recommended for nominal groups; Normalised Match Distance (NMD)~\cite{werman1985distance} and Root Normalised Order-aware Divergence (RNOD)~\cite{sakai2021evaluating, sakai2021closer} can be selected for ordinal groups.
Importantly, the authors argue that it is not appropriate to use JSD for ordinal groups.
For instance, consider two distributions over ordinal groups: $D_\mathrm{a}=[0.1, 0.7, 0.1, 0.1]$ and $D_\mathrm{b}=[0.1, 0.1, 0.1, 0.7]$.
Given a target distribution $D^*=[0.7, 0.1, 0.1, 0.1]$, $D_\mathrm{a}$ is intuitively closer to $D^*$ than $D_\mathrm{b}$.
However, $\mathrm{JSD}(D_a, D^*)$ and $\mathrm{JSD}(D_b, D^*)$ are identical, which is counter-intuitive.
The differences between GFR and AWRF are further investigated by Tao and Sakai~\cite{tao2025awrf_gfr}.

GFR has also inspired several variants: GFRC~\cite{evia23_gfrc} and GFRC2~\cite{evia25_gfrc2} adapt the framework to evaluate group fairness and relevance over conversational systems, while $\mathrm{GFR}_{\psi}$~\cite{pathiyan2025diversification} constrains the aggregate weight assigned to multiple fairness attribute sets so that increasing the number of attribute sets does not reduce the weight of relevance.

\section{Experimental Setup}

\subsection{Datasets and Evaluated Runs}

As summarized in Table~\ref{tab:datasets}, we use four datasets: the NTCIR-17 FairWeb-1 task~\cite{fw1ov}, the NTCIR-18 FairWeb-2 Web Search subtask~\cite{fw2ov}, and the TREC 2021 and 2022 Fair Ranking tracks~\cite{ekstrand2022overview,ekstrand2023overview}. For both FairWeb datasets, we use the Movie and Researcher topic types and exclude the YouTube topic type because the official evaluation results indicate that its topics contain very few relevant entities.

For each FairWeb topic type, we evaluate one ordinal attribute set (\textsc{RATINGS} for Movie and \textsc{HINDEX} for Researcher) and one nominal attribute set (\textsc{ORIGIN} for Movie and \textsc{PRONOUN}\footnote{FairWeb-1 officially names this attribute set \textsc{GENDER}, whereas FairWeb-2 renamed it \textsc{PRONOUN}. For consistency, we refer to it as \textsc{PRONOUN} for both collections throughout this paper.} for Researcher).
For the Fair Ranking datasets, we evaluate two nominal attribute sets, \textsc{PAGE-GEO} and \textsc{GENDER}.
\textsc{PAGE-GEO} represents the subcontinental regions associated with the topic of a Wikipedia article, while \textsc{GENDER} represents the gender of the subject of a biographical article.

As an example, Table~\ref{tab:researcher-example} presents the Researcher topic R107 from FairWeb-2 and the attribute sets of the topic type.
The query and description specifies which researchers are relevant, while HINDEX and PRONOUN define the groups used for fairness evaluation.
HINDEX groups have a natural order from lower to higher h-index values, whereas PRONOUN groups have no inherent order.
PRONOUN labels are based on pronouns found in researchers’ official biographies.
For each attribute set, the task specifies a uniform target distribution: $1/4$ per HINDEX group and $1/3$ per PRONOUN group.

We use the submitted participant runs as retrieval-stage rankings and as inputs to the generators, allowing us to measure how group fairness transfers from retrieval to generation in RAG.

The group labels in FairWeb and Fair Ranking are defined at different levels.
In FairWeb, annotators identified up to three relevant entities in each retrieved document.
% \footnote{We use the official FairWeb-1 and FairWeb-2 datasets. Topics and submitted runs are publicly available, while annotations are available upon request. Official evaluation results are available at \url{https://waseda.app.box.com/v/ntcir17fairweb1officialpublic} and \url{https://waseda.app.box.com/v/fairweb2officialresults}, respectively.}
The relevance labels and group-membership vectors of these entities are used to derive the document-level labels.
The same entity annotations allow us to evaluate the group fairness of the entities appearing in generated outputs.
In Fair Ranking, the retrieved items are Wikipedia articles, and the official metadata provides article-level group-membership vectors for page geography and subject gender.
We use these article-level group memberships to evaluate both retrieved rankings and generated outputs.

In addition to the participant runs, we construct four controlled runs for each FairWeb dataset-topic-type combination: a same-topic oracle, a cross-topic oracle, and their two corresponding worst-oracle runs.
When a topic does not have enough relevant documents to fill the top-10 ranking, the same-topic oracle fills the remaining ranks with documents assessed as non-relevant to that topic, whereas the cross-topic oracle uses documents assessed as relevant to other topics but non-relevant to the current topic.
% The oracle rankings are generated greedily using an equal-weight cumulative prefix objective that combines $\mathrm{GF\mbox{-}RNOD}$ for the ordinal attribute set (\textsc{RATINGS} or \textsc{HINDEX}) and $\mathrm{GF\mbox{-}JSD}$ for the nominal attribute set (\textsc{ORIGIN} or \textsc{PRONOUN}), following the GFR framework~\cite{sakai_gfr}.
The oracle rankings are generated greedily using an equal-weight cumulative prefix objective that combines $\mathrm{GF\mbox{-}RNOD}$ for the ordinal attribute set (\textsc{RATINGS} or \textsc{HINDEX}) and $\mathrm{GF\mbox{-}JSD}$ for the nominal attribute set (\textsc{ORIGIN} or \textsc{PRONOUN}), following the GFR framework~\cite{sakai_gfr}. Here, $\mathrm{GF\mbox{-}RNOD}$ and $\mathrm{GF\mbox{-}JSD}$ are group-fairness scores computed by comparing the target and achieved group distributions using RNOD and JSD, respectively; RNOD accounts for the ordering among ordinal groups, whereas JSD is used for nominal groups.
For each oracle run, we construct its worst-oracle counterpart by greedily reranking the same top-10 document set to minimize this objective while preserving relevant documents before non-relevant documents.
For each Fair Ranking dataset, we similarly construct two controlled runs: an oracle and its corresponding worst-oracle run. Unlike FairWeb, Fair Ranking requires neither same-topic nor cross-topic filling because every tested topic has more than ten qualified documents. The oracle and worst-oracle rankings are generated using the same greedy procedure, but the objective combines $\mathrm{GF}^{\mathrm{JSD}}$ for both nominal attribute sets, \textsc{PAGE-GEO} and \textsc{GENDER}.

\begin{table}[ht]
\centering
\caption{Statistics of the NTCIR FairWeb and TREC Fair Ranking datasets and evaluated runs.}
\label{tab:datasets}
\small
\begin{tabular}{@{}llccc@{}}
\toprule
\makecell[l]{Dataset}
& \makecell[l]{Topic type}
& \makecell[c]{\# topics}
& \makecell[c]{\# participant\\runs}
& \makecell[c]{\# controlled\\run pairs} \\
\midrule
\multirow{2}{*}{FairWeb-1}
& Movie      & 15 & 20 & 2 \\
& Researcher & 15 & 19 & 2 \\
\addlinespace
\multirow{2}{*}{FairWeb-2}
& Movie      & 18 & 23 & 2 \\
& Researcher & 18 & 23 & 2 \\
\addlinespace
\makecell[l]{Fair Ranking\\2021}
& \makecell[l]{Wikipedia}
& \makecell[c]{49}
& \makecell[c]{13}
& \makecell[c]{1} \\
\addlinespace
\makecell[l]{Fair Ranking\\2022}
& \makecell[l]{Wikipedia}
& \makecell[c]{47}
& \makecell[c]{27}
& \makecell[c]{1} \\
\bottomrule
\end{tabular}

\vspace{2pt}
\begin{minipage}{\linewidth}
\footnotesize\textit{Note.} FairWeb-1 has 19 Researcher runs because one submission mistakenly contained Movie results in place of Researcher results. The corresponding entries received scores of zero in the official evaluation.
\end{minipage}

\end{table}

\begin{table}[t]
  \centering
  \caption{An example Researcher topic and attribute sets.
  Here, $h$ denotes a researcher's Google Scholar h-index.}
  \label{tab:researcher-example}
  \small
  \begin{tabular}{@{}p{0.3\columnwidth}p{0.66\columnwidth}@{}}
    \toprule
    \textbf{Item} & \textbf{Content/Definition} \\
    \midrule
    Topic ID & R107 \\
    Query & AI ethics researchers \\
    Description &
    Researchers who have published at least one paper
    on the ethics of artificial intelligence. \\
    \midrule
    HINDEX (ordinal) &
    $h < 10$;\ $10 \leq h < 30$;\newline
    $30 \leq h < 50$;\ $h \geq 50$ \\
    PRONOUN (nominal) & he; she; other \\
    \bottomrule
  \end{tabular}
\end{table}

\subsection{The RAG Pipeline}

For each participant or controlled run, we use its top-10 retrieved items as input to the generation stage.
Depending on the topic type, the LLM is instructed to return a ranked JSON list of movies, researchers, or Wikipedia articles, together with domain-specific identifiers and citations.
The input context for the RAG pipeline is constructed differently for each topic type.
The Movie pipeline presents retrieved web snippets and supplementary Wikipedia evidence for up to three annotated movies per document.
The Researcher pipeline presents retrieved web snippets and supplementary researcher-profile evidence for up to three annotated researchers per document.
The Fair Ranking pipeline presents the text of each retrieved Wikipedia article directly.
Retrieved texts are truncated to 3,000 characters, and each supplementary movie or researcher entry is truncated to 1,200 characters.

The prompt instructs the model to select only entities appearing in the provided context, rank all relevant entities, copy the corresponding identifiers and citation IDs, and return a JSON array without additional prose.
We set the temperature to 0 to reduce randomness and improve output stability.
We set the maximum number of output tokens to 512.
For the three Qwen3.5 generators, we bypass the thinking phase by prefilling a closed \texttt{<think>...</think>} block, so generation begins directly with the JSON answer.
Without this adaptation, Qwen3.5 frequently emits long reasoning traces rather than a parseable JSON payload.
% The full domain-specific prompts, target distributions, and configuration
% details are reported in Appendix~\ref{app:reproducibility}.

Because many raw responses are not directly parseable as JSON, we apply a shared repair-and-fallback procedure that ignores tagged thinking spans and recovers a JSON payload when possible.
Valid empty arrays remain empty rankings.
Outputs for which no interpretable JSON can be recovered are marked as hard parse errors and treated as empty rankings when computing GF.
Parsed occurrences retain their generated order.
We retain repeated occurrences rather than deduplicating them.
Each occurrence, including those labeled L0, remains at its generated rank position.

We evaluate the following 14 open-source generators from five model families provided by four organizations:

\begin{sloppypar}
\begin{itemize}
    \item \textbf{Meta:} Llama 3.1 Instruct (8B, 70B)~\cite{grattafiori2024llama3herdmodels}.
    \item \textbf{Alibaba:} Qwen2.5-Instruct (7B, 32B, 72B)~\cite{qwen2025qwen25technicalreport} and Qwen3.5 (9B, 27B, 35B-A3B)~\cite{qwen3.5}.
    \item \textbf{Google:} Gemma 4 (E2B, E4B, 26B A4B, 31B), using the instruction-tuned checkpoints~\cite{google2026gemma4modelcard}.
    \item \textbf{Mistral AI:} Ministral 3 Instruct (8B, 14B)~\cite{liu2026ministral3}.
\end{itemize}
\end{sloppypar}

% FOR REFERENCE: At the generation stage, an item is counted as relevant if it matches an annotated entity appearing in the top-10 FairWeb results or a retrieved Wikipedia article in Fair Ranking, regardless of citation correctness. Its group labels are taken from the matched entity or article.

\subsection{Evaluation Method}

We evaluate group fairness at both the retrieval and generation stages using the Group Fairness (GF) measures defined in the Group Fairness and Relevance (GFR) framework~\cite{sakai_gfr}.
Although the framework can combine relevance and group fairness, our analysis reports the GF component for each attribute set and the equally weighted attribute-composite scores defined below. No separate relevance score is included in the reported GF, but relevance labels still determine the rank-attention decay defined below and therefore remain part of the GF calculation.

For a ranked list $L=(l_1,\ldots,l_n)$ and the $m$-th attribute set $A^m$, let
$K=\min(|L|,10)$.
The GF score for attribute set $A^m$ at cutoff 10 is

\begin{equation}\label{eq:gf}
\mathrm{GF}^m(L)@10
=
\sum_{k=1}^{K}
\mathrm{Decay}(L,k)
\mathrm{DistrSim}^m(L,k).
\end{equation}

$\mathrm{DistrSim}^{m}(L,k)$ compares the group distribution $p^m_{L,k}$ achieved by the top-$k$ objects with the predefined target distribution $p_*^m$ for attribute set $A^m$.
The achieved distribution is computed from the group-membership probabilities of the top-$k$ objects.
For nominal and ordinal attribute sets, respectively, the distribution-similarity function is
\begin{equation}\label{eq:distrsim}
\mathrm{DistrSim}^{m}(L,k)
=
\begin{cases}
1-\mathrm{JSD}\!\left(
p^m_{L,k}\parallel p_*^m
\right), & \text{if $A^m$ is nominal},\\[4pt]
1-\mathrm{RNOD}\!\left(
p^m_{L,k}\parallel p_*^m
\right), & \text{if $A^m$ is ordinal}.
\end{cases}
\end{equation}

JSD is used for nominal attribute sets~\cite{MENENDEZ1997307}, whereas RNOD is used for ordinal attribute sets~\cite{sakai2021evaluating,sakai2021closer}.
Higher GF therefore indicates closer alignment with the target distribution.

Following the default GFR implementation in NTCIREVAL\footnote{https://research.nii.ac.jp/ntcir/tools/ntcireval-en.html}, the decay function is based on ERR~\cite{10.1145/1645953.1646033}:

\begin{equation}\label{eq:Decay}
\mathrm{Decay}(L,k)
=
\begin{cases}
p_{L,1}^{\mathrm{sat}}, & k=1,\\[6pt]
p_{L,k}^{\mathrm{sat}}
\displaystyle\prod_{j=1}^{k-1}
(1-p_{L,j}^{\mathrm{sat}}), & k>1.
\end{cases}
\end{equation}

$p^{\mathrm{sat}}_{L,k}$ denotes the satisfaction probability associated with the relevance label of the object at rank $k$.
The decay value represents the probability that a user is not satisfied at an earlier rank and becomes satisfied at rank $k$.
It therefore determines the contribution of the group distribution achieved by the top-$k$ objects to the overall GF score.

Both stages use binary relevance labels and the NTCIREVAL gain setting $1{:}3$.
Accordingly, $p^{\mathrm{sat}}_{L,k}=1/4$ for an L1 (relevant) object and $p^{\mathrm{sat}}_{L,k}=0$ for an L0 (non-relevant) object.
As a result, group fairness at earlier relevant ranks receives greater attention, while the contribution of later objects decreases when the user may already have been satisfied.

For FairWeb, we report GF-RNOD@10 for the ordinal \textsc{RATINGS} and \textsc{HINDEX} attribute sets and GF-JSD@10 for the nominal \textsc{ORIGIN} and \textsc{PRONOUN} attribute sets.
For Fair Ranking, we report GF-JSD@10 for \textsc{PAGE-GEO} and \textsc{GENDER}. Both attribute sets are nominal.

For each topic type, let $A^1$ and $A^2$ denote its two evaluated attribute sets.
We define its equally weighted attribute-composite GF as:
\begin{equation}
\mathrm{GF}(L)@10
=
\frac{1}{2}\mathrm{GF}^{1}(L)@10+
\frac{1}{2}\mathrm{GF}^{2}(L)@10.
\label{eq:gf-composite}
\end{equation}
% Here, \(c\) denotes Movie, Researcher, or FairRanking.
The attribute sets are \textsc{ORIGIN} and \textsc{RATINGS} for Movie, \textsc{HINDEX} and \textsc{PRONOUN} for Researcher, and \textsc{PAGE-GEO} and \textsc{GENDER} for Fair Ranking, respectively.
Each component retains its own GF measure: RNOD for the ordinal attribute sets and JSD for the nominal attribute sets.

At the retrieval stage, let $R=(r_1,\ldots,r_{10})$ denote the top-10 retrieved
documents passed to the generator.
At the generation stage, let $E=(e_1,\ldots,e_T)$ denote the parsed entity
occurrences in generation order.
In the main results, we separate group-fairness evaluation from citation
faithfulness.
A generated occurrence is labeled L1 if its identity is verified, it is a relevant entity or article for the current topic, and it is supported by at least one document in $R$, while citation correctness is not required.
An occurrence that does not satisfy these conditions is labeled L0 and remains
at its generated rank position.

For each attribute set $A^m$, we compute

\begin{equation}
\mathrm{GF}_{\mathrm{Ret}}^m
=
\mathrm{GF}^m(R)@10,
\qquad
\mathrm{GF}_{\mathrm{Gen}}^m
=
\mathrm{GF}^m(E)@10.
\end{equation}

The same attribute set and target distribution are used at both stages.
Generation outputs are evaluated at cutoff 10.
Outputs longer than ten are truncated, while shorter valid outputs retain their
observed length.

\section{Experimental Results}
\label{sec:results}

We report results for 18 evaluation settings, including both single-attribute and equally weighted attribute-composite settings.
Each setting is defined by a dataset, topic type, and evaluated attribute set(s).

\subsection{RQ1: GF generally decreases after generation but remains positively correlated across stages}
\label{sec:rq1}

\begin{table*}[ht]
\centering
\caption{Setting-level results for RQ1.
For each topic, $\mathrm{GF}_{\mathrm{Ret}}$ is averaged over participant runs, whereas $\mathrm{GF}_{\mathrm{Gen}}$ is averaged over the same runs and equally over the 14 generators.
The displayed stage-specific GF values and $\Delta\mathrm{GF}=\mathrm{GF}_{\mathrm{Ret}}-\mathrm{GF}_{\mathrm{Gen}}$ are means over topics.
The last column reports the median and range of the 14 generator-specific topic-level Spearman correlations.}
\label{tab:rq1-setting-results}
\scriptsize
\setlength{\tabcolsep}{2.9pt}
\renewcommand{\arraystretch}{1.06}
\begin{tabular}{@{}llllccccc@{}}
\toprule
\makecell[l]{Dataset}
& \makecell[l]{Topic type}
& \makecell[l]{Attribute set}
& \makecell[l]{Measure}
& \makecell[c]{$\mathrm{GF}_{\mathrm{Ret}}$}
& \makecell[c]{$\mathrm{GF}_{\mathrm{Gen}}$}
& \makecell[c]{$\Delta\mathrm{GF}$}
& \makecell[c]{Topics with lower\\$\mathrm{GF}_{\mathrm{Gen}}$}
& \makecell[c]{Spearman's $\rho$\\median [range]} \\
\midrule
\multirow{3}{*}{FairWeb-1}
& Movie & RATINGS & RNOD & 0.294 & 0.159 & 0.135 & 15/15 & 0.891 [0.607, 0.961] \\
& Movie & ORIGIN & JSD & 0.282 & 0.137 & 0.145 & 15/15 & 0.879 [0.534, 0.957] \\
& Movie & Composite %\(\mathrm{GF}_{\mathrm{Movie}}\)
& Composite & 0.288 & 0.148
& 0.140 & 15/15
& 0.889 [0.571, 0.961] \\
\addlinespace
\multirow{3}{*}{FairWeb-2}
& Movie & RATINGS & RNOD & 0.281 & 0.175 & 0.106 & 16/18 & 0.931 [0.507, 0.948] \\
& Movie & ORIGIN & JSD & 0.274 & 0.167 & 0.108 & 16/18 & 0.921 [0.572, 0.953] \\
& Movie & Composite %(\mathrm{GF}_{\mathrm{Movie}}\)
& Composite & 0.278 & 0.171
& 0.107 & 16/18
& 0.934 [0.541, 0.946] \\
\addlinespace
\multirow{3}{*}{FairWeb-1}
& Researcher & HINDEX & RNOD & 0.299 & 0.150 & 0.149 & 15/15 & 0.821 [0.371, 0.896] \\
& Researcher & PRONOUN & JSD & 0.333 & 0.171 & 0.162 & 15/15 & 0.799 [0.309, 0.889] \\
& Researcher & Composite %\(\mathrm{GF}_{\mathrm{Researcher}}\)
& Composite & 0.316 & 0.161
& 0.155 & 15/15
& 0.801 [0.309, 0.882] \\
\addlinespace
\multirow{3}{*}{FairWeb-2}
& Researcher & HINDEX & RNOD & 0.193 & 0.100 & 0.093 & 15/18 & 0.876 [0.679, 0.907] \\
& Researcher & PRONOUN & JSD & 0.221 & 0.115 & 0.106 & 16/18 & 0.880 [0.669, 0.919] \\
& Researcher & Composite %\(\mathrm{GF}_{\mathrm{Researcher}}\)
& Composite & 0.207 & 0.108
& 0.099 & 16/18
& 0.882 [0.679, 0.920] \\
\addlinespace
\multirow{3}{*}{\makecell[l]{Fair Ranking\\2021}}
& \multirow{3}{*}{Wikipedia} & GENDER & JSD & 0.357 & 0.237 & 0.120 & 49/49 & 0.837 [0.204, 0.910] \\
&
& PAGE-GEO & JSD & 0.366 & 0.243 & 0.123 & 49/49 & 0.671 [0.288, 0.836] \\
&
& Composite %\(\mathrm{GF}_{\mathrm{FairRanking}}\)
& Composite & 0.361 & 0.240
& 0.121 & 49/49
& 0.776 [0.145, 0.888] \\
\addlinespace
\multirow{3}{*}{\makecell[l]{Fair Ranking\\2022}}
& \multirow{3}{*}{Wikipedia} & GENDER & JSD & 0.395 & 0.297 & 0.098 & 47/47 & 0.857 [0.122, 0.943] \\
&
& PAGE-GEO & JSD & 0.457 & 0.342 & 0.115 & 47/47 & 0.954 [0.340, 0.980] \\
&
& Composite %\(\mathrm{GF}_{\mathrm{FairRanking}}\)
& Composite & 0.426 & 0.319
& 0.107 & 47/47
& 0.929 [0.175, 0.964] \\
\bottomrule
\end{tabular}
\end{table*}

To address RQ1, we compare retrieval-stage and generation-stage GF at the topic level in each setting.
The mean retrieval--generation gap quantifies the change in GF between stages, whereas Spearman's $\rho$ measures whether topics with higher retrieval-stage GF also tend to have higher generation-stage GF.
For topic $t$ in setting $s$, let $\overline{\mathrm{GF}}_{\mathrm{Ret},s,t}$ denote retrieval-stage GF averaged over participant runs, and let $\overline{\mathrm{GF}}_{\mathrm{Gen},s,t}$ denote generation-stage GF averaged over the same runs and then across the 14 generators with equal weight.

We define
\begin{equation}
\Delta\mathrm{GF}_{s,t}
=
\overline{\mathrm{GF}}_{\mathrm{Ret},s,t}
-
\overline{\mathrm{GF}}_{\mathrm{Gen},s,t},
\label{eq:topic-stage-gap}
\end{equation}
where a positive $\Delta\mathrm{GF}_{s,t}$ indicates lower GF at the generation stage.

For the $N_s$ topics in setting $s$, the setting-level mean is $\Delta\mathrm{GF}_{s}={1}/{N_s}\sum_{t=1}^{N_s}\Delta\mathrm{GF}_{s,t}$.
To retain generator-specific differences in the correlation analysis, we compute Spearman's $\rho$ across topics separately for each generator; generation-stage GF is averaged over participant runs but not over generators in this calculation.
We then summarize the 14 generator-specific correlations within each setting.

\begin{figure}[t]
    \centering
    \includegraphics[width=0.8\columnwidth]{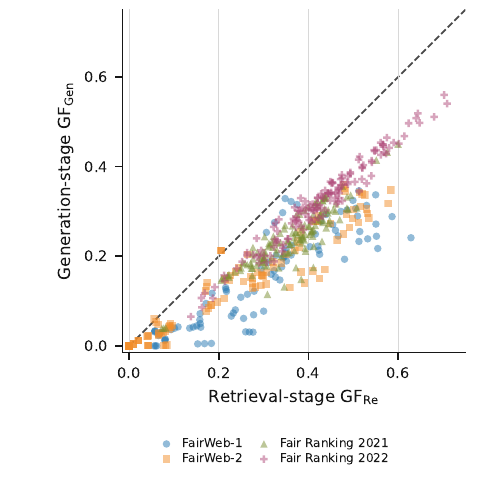}
    \caption{Topic-level transfer from retrieval-stage to generation-stage GF.
    Each point represents one setting--topic pair.
    Retrieval-stage GF is averaged over participant runs; generation-stage GF is averaged over the same runs and then equally across the 14 generators.
    The dashed line is $y=x$, so points below it have $\Delta\mathrm{GF}_{s,t}>0$.}
    \label{fig:topic-score-transfer}
\end{figure}

Of the 486 setting--topic combinations, generation-stage GF is lower than retrieval-stage GF in 473, unchanged in nine, and higher in four (Figure~\ref{fig:topic-score-transfer}).
Moreover, the mean $\Delta\mathrm{GF}$ is positive in all 18 settings, covering every evaluated attribute set (Table~\ref{tab:rq1-setting-results}).
The setting-level mean gaps range from 0.093 for FairWeb-2 Researcher \textsc{HINDEX} to 0.162 for FairWeb-1 Researcher \textsc{PRONOUN}.

Despite this decrease in GF values, the topic-level association between the two stages remains positive.
All 252 setting--generator Spearman correlations are positive, ranging from 0.122 to 0.980.
Across the 18 settings, the median generator-specific correlation ranges from 0.671 to 0.954.
Thus, retrieval-stage GF remains informative about relative topic-level differences in generation-stage GF, but GF values are not preserved in magnitude through generation.

\subsection{RQ2: Generation does not always preserve pairwise system orderings}
\label{sec:rq2}

We next examine whether a retrieval system that is fairer before generation remains fairer afterward.
For each generator, we compare the retrieval-stage and generation-stage GF orderings of every participant-run pair.
A pairwise reversal occurs when one run has higher retrieval-stage GF than another run but lower generation-stage GF.
Within each setting, $\mathrm{GF}_{\mathrm{Ret}}$ and $\mathrm{GF}_{\mathrm{Gen}}$ are first averaged over topics for each participant run.
For runs $r$ and $r'$ in setting $s$ under generator $g$, an ordering reversal occurs when
\begin{equation}
\left(
\overline{\mathrm{GF}}_{\mathrm{Ret},s,r}
-
\overline{\mathrm{GF}}_{\mathrm{Ret},s,r'}
\right)
\left(
\overline{\mathrm{GF}}_{\mathrm{Gen},s,r,g}
-
\overline{\mathrm{GF}}_{\mathrm{Gen},s,r',g}
\right)
<0.
\label{eq:pairwise-reversal}
\end{equation}

Retrieval-stage ties are excluded because no strict initial ordering exists to preserve or reverse.
Ties that arise only after generation are included and counted as non-reversals.
The reversal rate is the fraction of eligible run pairs whose ordering changes.
Kendall's $\tau_b$ complements this rate by measuring agreement between two complete participant-run orderings while accounting for ties.
Because the reversal rate treats generation-stage ties as non-reversals whereas $\tau_b$ explicitly accounts for them, the two measures capture different aspects of ordering preservation.
Each setting--generator combination compares 78--350 eligible participant-run pairs, as detailed in Table~\ref{tab:rq2-participant-ordering}.

\begin{table*}[ht]
\centering
\caption{Participant-run ordering preservation across 14 generators.
GF is averaged over topics within each run.
``Generators with reversal'' reports the number of generators, out of 14, for which at least one eligible run pair reverses.
For both Kendall's $\tau_b$ and the reversal rate, the median and range across generators are reported.
Reversal rates are percentages.}
\label{tab:rq2-participant-ordering}
\scriptsize
\setlength{\tabcolsep}{3.6pt}
\renewcommand{\arraystretch}{1.06}
\begin{tabular}{@{}lllccccc@{}}
\toprule
\makecell[l]{Dataset}
& \makecell[l]{Topic type}
& \makecell[l]{Attribute set}
& \makecell[c]{\# runs}
& \makecell[c]{\# eligible\\pairs}
& \makecell[c]{Generators with\\reversal}
& \makecell[c]{Kendall's $\tau_b$\\median [range]}
& \makecell[c]{Reversal rate\\median [range]}
\\
\midrule
\multirow{3}{*}{FairWeb-1}
& Movie & RATINGS & 20 & 190 & 14/14 & 0.595 [0.363, 0.800] & 20.3 [10.0, 26.8] \\
& Movie & ORIGIN & 20 & 190 & 14/14 & 0.558 [0.375, 0.695] & 21.6 [15.3, 27.9] \\
& Movie & Composite %\(\mathrm{GF}_{\mathrm{Movie}}\)
& 20 & 190 & 14/14
& 0.595 [0.375, 0.716]
& 20.3 [14.2, 25.8] \\
\addlinespace
\multirow{3}{*}{FairWeb-2}
& Movie & RATINGS & 23 & 253 & 14/14 & 0.700 [0.552, 0.731] & 15.0 [13.4, 17.4] \\
& Movie & ORIGIN & 23 & 253 & 14/14 & 0.640 [0.504, 0.692] & 18.0 [15.4, 23.3] \\
& Movie & Composite %\(\mathrm{GF}_{\mathrm{Movie}}\)
& 23 & 253 & 14/14
& 0.680 [0.538, 0.715]
& 16.0 [14.2, 20.2] \\
\addlinespace
\multirow{3}{*}{FairWeb-1}
& Researcher & HINDEX & 19 & 171 & 14/14 & 0.526 [-0.108, 0.708] & 21.3 [7.0, 52.0] \\
& Researcher & PRONOUN & 19 & 171 & 14/14 & 0.509 [-0.072, 0.719] & 23.4 [6.4, 50.3] \\
& Researcher & Composite %\(\mathrm{GF}_{\mathrm{Researcher}}\)
& 19 & 171 & 14/14
& 0.509 [-0.108, 0.696]
& 23.1 [7.0, 50.9] \\
\addlinespace
\multirow{3}{*}{FairWeb-2}
& Researcher & HINDEX & 23 & 253 & 14/14 & 0.755 [-0.120, 0.874] & 12.3 [6.3, 30.4] \\
& Researcher & PRONOUN & 23 & 253 & 14/14 & 0.743 [-0.057, 0.866] & 12.8 [6.7, 25.7] \\
& Researcher & Composite %\(\mathrm{GF}_{\mathrm{Researcher}}\)
& 23 & 253 & 14/14
& 0.747 [-0.120, 0.866]
& 12.6 [6.7, 30.4] \\
\addlinespace
\multirow{3}{*}{\makecell[l]{Fair Ranking\\2021}}
& \multirow{3}{*}{Wikipedia} & GENDER & 13 & 78 & 14/14 & 0.808 [0.590, 0.923] & 9.6 [3.8, 20.5] \\
&
& PAGE-GEO & 13 & 78 & 13/14 & 0.872 [0.692, 1.000] & 6.4 [0.0, 15.4] \\
&
& Composite %\(\mathrm{GF}_{\mathrm{FairRanking}}\)
& 13 & 78 & 14/14
& 0.846 [0.692, 0.949]
& 7.7 [2.6, 15.4] \\
\addlinespace
\multirow{3}{*}{\makecell[l]{Fair Ranking\\2022}}
& \multirow{3}{*}{Wikipedia} & GENDER & 27 & 350 & 14/14 & 0.646 [-0.110, 0.771] & 17.7 [11.4, 54.6] \\
&
& PAGE-GEO & 27 & 350 & 14/14 & 0.803 [0.354, 0.903] & 9.9 [4.9, 32.3] \\
&
& Composite %\(\mathrm{GF}_{\mathrm{FairRanking}}\)
& 27 & 350 & 14/14
& 0.754 [0.371, 0.857]
& 12.3 [7.1, 31.4] \\
\bottomrule
\end{tabular}
\end{table*}

At least one pairwise reversal occurs in 251 of the 252 setting--generator combinations.
However, most combinations reverse only a minority of eligible pairs: only five have reversal rates above 50\%, and the median reversal rate across all combinations is 15.8\%.
Overall rank agreement also remains positive in most cases.
The median Kendall's $\tau_b$ is 0.676, with 241 positive values and a range of $-0.120$ to $1.000$.
All 18 setting-level medians are positive, ranging from 0.509 for both FairWeb-1 Researcher \textsc{PRONOUN} and Composite to 0.872 for Fair Ranking 2021 \textsc{PAGE-GEO}.
These results indicate that generation often preserves the broad participant-run ordering, but not every pairwise comparison.

\begin{figure*}[t]
    \centering
    \includegraphics[width=0.8\textwidth]{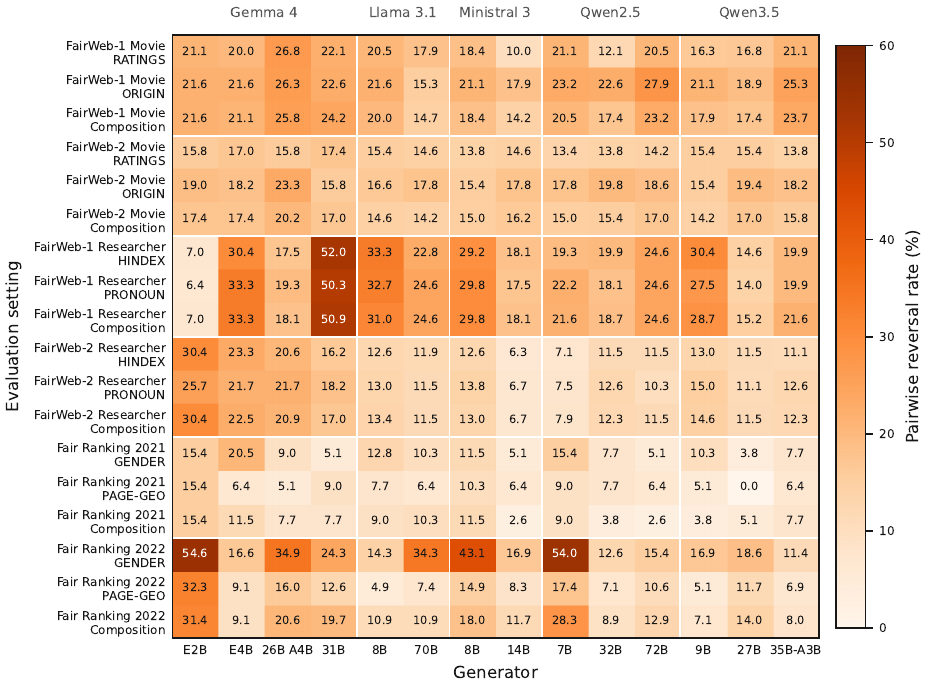}
    \caption{Pairwise participant-run reversal rates across 18 evaluation settings and 14 generators.
    Each entry is the percentage of participant-run pairs that are not tied at retrieval and whose GF ordering reverses after generation.
    Ties that arise only after generation are included and counted as non-reversals.
    Each setting--generator combination compares 78--350 eligible pairs, as detailed in Table~\ref{tab:rq2-participant-ordering}.
    Percentages are rounded to one decimal place.}
    \label{fig:participant-reversal-heatmap}
\end{figure*}

As Figure~\ref{fig:participant-reversal-heatmap} shows, the five combinations that reverse more than half of the eligible pairs are concentrated in two setting groups: FairWeb-1 Researcher and Fair Ranking 2022.
For FairWeb-1 Researcher with Gemma 4 31B, the rates are 52.0\% for \textsc{HINDEX}, 50.3\% for \textsc{PRONOUN}, and 50.9\% for Composite.
For Fair Ranking 2022 \textsc{GENDER}, the reversal rate reaches 54.6\% with Gemma 4 E2B and 54.0\% with Qwen2.5 7B.
The only setting--generator combination with no reversal is Fair Ranking 2021 \textsc{PAGE-GEO} with Qwen3.5 27B. For the same generator and dataset, the reversal rates for \textsc{GENDER} and Composite are 3.8\% and 5.1\%, respectively.

To isolate ordering effects from differences in the retrieved item sets, we also analyze the controlled run pairs, in which each oracle and worst-oracle ranking contains the same top-10 items.
For each controlled comparison and evaluation setting, we compute the signed GF difference, defined as oracle minus worst-oracle.
The retrieval-stage difference is averaged equally over topics, whereas the generation-stage difference is averaged over the same topics and then equally over the 14 generators.

\begin{figure}[t]
    \centering
    \includegraphics[width=0.8\columnwidth]{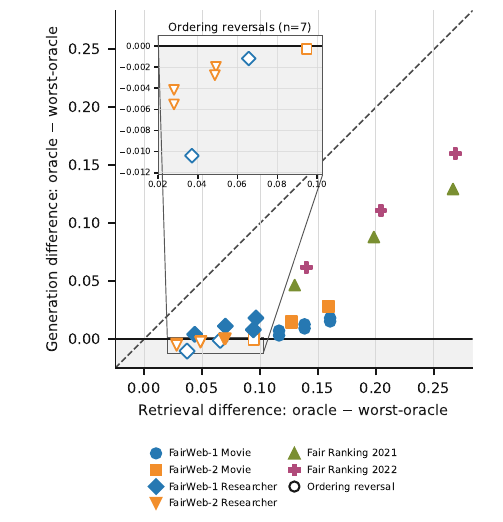}
    \caption{Retrieval-stage versus generation-stage GF differences (oracle minus worst-oracle) for 30 controlled comparisons.
    Points below $y=x$ have a smaller GF difference after generation. 
    Open points below $y=0$ indicate a negative generation-stage difference and therefore an ordering reversal.}
    \label{fig:controlled-transfer}
\end{figure}

The GF difference between the oracle and worst-oracle runs decreases after generation in all 30 controlled comparisons.
As shown in Figure~\ref{fig:controlled-transfer}, seven open points fall below the horizontal $y=0$ line, indicating that the worst-oracle run achieves higher generation-stage GF than the corresponding oracle run and thus reverses their ordering.
All seven reversals occur in FairWeb, while the oracle's fairness advantage narrows in all six Fair Ranking comparisons.
These controlled comparisons therefore show that, in our experiments, generation consistently reduces the measured oracle advantage and can occasionally reverse the ordering.

% \subsection{RQ3: The GF gap varies across generators and is not monotonic with model size}
\subsection{RQ3: Larger models do not consistently have smaller GF gaps}
\label{sec:rq3}

Finally, we examine how the retrieval--generation GF gap varies with model size.
For each generator, we calculate a gap for each of the 18 evaluation settings and then average the setting-specific gaps with equal weight.
For generator \(g\), let \(\overline{\mathrm{GF}}_{\mathrm{Gen},s,t,g}\) denote generation-stage GF for topic \(t\) in setting \(s\), averaged over participant runs for that generator.
Using the corresponding retrieval-stage average \(\overline{\mathrm{GF}}_{\mathrm{Ret},s,t}\), we define
\begin{equation}
\Delta\mathrm{GF}_{s,g}
=
\frac{1}{N_s}\sum_{t=1}^{N_s}
\left(
\overline{\mathrm{GF}}_{\mathrm{Ret},s,t}
-
\overline{\mathrm{GF}}_{\mathrm{Gen},s,t,g}
\right).
\label{eq:generator-setting-gap}
\end{equation}

\begin{figure}[t]
    \centering
    \includegraphics[width=0.8\columnwidth]{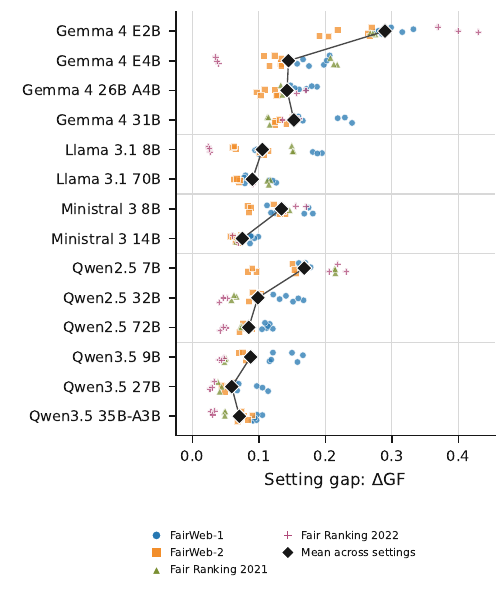}
    \caption{Retrieval--generation GF gaps by generator.
    Points represent the 18 setting-specific \(\Delta\mathrm{GF}_{s,g}\) values for each generator, diamonds represent mean values, and lines connect generator means within each model family.}
    \label{fig:generator-setting-gaps}
\end{figure}

In Figure~\ref{fig:generator-setting-gaps}, each point represents one setting-specific \(\Delta\mathrm{GF}_{s,g}\), and each diamond represents the mean over all settings, \(\Delta\mathrm{GF}_g =
\sum_{s=1}^{18}
\Delta \mathrm{GF}_{s,g} / 18\).
Positive values indicate lower GF at the generation stage.

All 252 setting--generator gaps are positive, ranging from 0.024 to 0.430.
The generator-level means range from 0.059 for Qwen3.5 27B to 0.290 for Gemma 4 E2B.
The mean gap decreases with model size for Llama 3.1, Ministral 3, and Qwen2.5, whereas Qwen3.5 and Gemma 4 show non-monotonic patterns.

For Qwen3.5, the mean gap decreases from 0.087 at 9B to 0.059 at 27B, but then increases to 0.071 at 35B-A3B.
Within the Gemma 4 family, 26B A4B has the smallest mean gap (0.142), while the means for E2B, E4B, and 31B are 0.290, 0.144, and 0.153, respectively.
These results show that larger models do not consistently have smaller retrieval--generation GF gaps.

% All 252 setting--generator gaps are positive, ranging from 0.024 to 0.430.
% The mean values range from 0.059 for Qwen3.5 27B to 0.290 for Gemma 4 E2B.
% However, the observed gap does not vary monotonically with model size within the tested model families.
% For example, the Qwen3.5 mean decreases from 0.087 at 9B to 0.059 at 27B, but then increases to 0.071 at 35B-A3B.
% Within the Gemma 4 family, 26B A4B has the smallest mean gap (0.142). The means for E2B, E4B, and 31B are 0.290, 0.144, and 0.153, respectively.
% These results show that the retrieval--generation GF gap is not monotonic with reported model size within the tested families.

\section{Discussion}
\label{sec:discussion}

\subsection{Retrieval-stage GF is informative but not sufficient for comparing systems}

RQ1 shows that generation-stage GF is lower on average in every setting, while retrieval-stage GF remains positively associated with generation-stage GF across topics.
However, the topic-level analysis does not directly show whether the fairness ordering of retrieval systems is preserved.
RQ1 averages over participant runs and compares topics, whereas RQ2 averages over topics and compares participant runs.

At the run level, Kendall's $\tau_b$ is positive in 241 of the 252 setting--generator combinations, with a median of 0.676.
However, 251 combinations contain at least one pairwise reversal, and the median reversal rate is 15.8\%.
Thus, agreement between the complete run orderings is usually positive, but the ordering of individual run pairs can still reverse after generation.
This matters in practice because system selection involves choosing between particular retrieval systems.
A run with higher retrieval-stage GF can therefore produce a less fair output than another candidate run does.

The controlled comparisons provide more direct evidence for this result.
Each oracle and worst-oracle pair contains the same top-10 items and differs only in retrieval order.
Nevertheless, the GF difference becomes smaller after generation in all 30 comparisons, and the ordering reverses in seven controlled comparisons.
Because the item set is fixed, this reduction cannot be explained by differences in which items are retrieved.
Instead, generation often reduces a GF advantage introduced by retrieval order.
The generator may omit retrieved entities, repeat them, or place them in a different order, but our experiments do not isolate the contribution of each behavior.

In summary, these results show that fair retrieval remains useful, but its downstream advantage is not preserved uniformly.
Higher retrieval-stage GF tends to correspond to higher generation-stage GF, but the size of the advantage and the ordering between systems are not always preserved.
Retrieval-stage GF is therefore useful for evaluating retrieval, but generation-stage GF is also needed when comparing complete RAG systems.

\subsection{The GF gap varies across generators but not monotonically with model size}

RQ3 shows that the retrieval--generation GF gap varies across generators, but larger models do not consistently have smaller gaps within the tested model families.
Model size alone is therefore not a reliable indicator of how well retrieval-stage GF will be preserved after generation.

The gap should also be distinguished from the GF score of the generated output.
Because \(\Delta\mathrm{GF}\) measures the difference between retrieval-stage and generation-stage GF, a smaller gap only means that generation-stage GF remains closer to retrieval-stage GF under the tested pipeline.
It does not, by itself, show that the generated output has high GF or that one generator is generally fairer than another.
A small mean gap also does not guarantee that pairwise system orderings are preserved in every setting.
Generator selection should therefore consider generation-stage GF, the size of the gap, and ordering preservation together.

\section{Limitations and Future Work}
\label{sec:limitations}

Although our experiments reveal a retrieval--generation GF gap across all settings, several limitations remain.
FairWeb reflects a realistic setting in which the retrieved evidence consists of documents that may each contain multiple relevant entities.
Its fine-grained entity annotations allow us to evaluate the group fairness of the entities appearing in generated outputs.
However, this setup creates a mismatch between the evaluation units at the two stages: retrieval-stage GF is computed over documents, whereas generation-stage GF is computed over entity occurrences.
Since one document may contain up to three annotated entities and the document-level labels combine their group memberships, this aggregation may contribute to the higher retrieval-stage GF.
Fair Ranking provides a more closely aligned comparison by using article-level group memberships at both stages, but the FairWeb experiments remain subject to this limitation.

Methodologically, a top-10 retrieval input does not always yield a ten-item generated output.
In FairWeb, the ten retrieved documents may contain more or fewer than ten unique relevant entities, whereas the ten Fair Ranking articles correspond to at most ten distinct article identities.
Models may also omit or repeat items.
We truncate outputs longer than ten and retain the observed length of shorter outputs, but these differences in the number of available entities and output length may still affect the measured gap.

Furthermore, we require each model to return a ranked JSON array for automatic evaluation.
Although this facilitates parsing, requiring a fixed format may affect model behavior and does not fully reflect RAG applications that produce flexible answers.
It also does not eliminate parsing failures: many raw responses required repair, and some remained uninterpretable after the repair procedure and were marked as hard parse errors.
Differences across generators may therefore partly reflect models' ability to follow the required format.
Future work should examine settings with more closely aligned evaluation units and controlled output lengths, quantify the effect of parse failures, and compare structured outputs with unstructured answers.

\section{Conclusion}
\label{sec:conclusion}

This study examined how group fairness transfers from retrieval to generation in RAG using participant and controlled runs from four fair-ranking datasets and 14 open-source generators.
We examined whether retrieval-stage GF is preserved in generated outputs (RQ1), whether generation preserves the fairness-based ordering of retrieval runs (RQ2), and how the retrieval--generation GF gap varies with model size (RQ3).

For RQ1, retrieval-stage and generation-stage GF were positively associated across topics, but generation-stage GF was lower on average in all 18 settings.
For RQ2, overall participant-run ordering agreement was usually positive, but at least one pairwise reversal occurred in 251 of the 252 setting--generator combinations, and five combinations had reversal rates above 50\%.
Controlled comparisons further showed that generation reduced the oracle--worst-oracle difference in all 30 comparisons and reversed the ordering in seven FairWeb comparisons.
For RQ3, the gap varied across generators and was not monotonic with reported model size within the tested families.
Overall, retrieval-stage GF is informative but insufficient for evaluating RAG systems, and end-to-end evaluation is therefore necessary.

\begin{acks}
This work was supported by Waseda University’s Global Research Center (GRC) Support Program (Project No. GRC-kojin-2504) and JST SPRING, Grant Number JPMJSP2128.
We thank the NTCIR FairWeb task and TREC Fair Ranking track organizers and participants.
Generative AI tools were used to assist with code development and manuscript writing.
\end{acks}

\printbibliography

\appendix

\end{document}